\documentclass[aps,prb,reprint,superscriptaddress,longbibliography]{revtex4-2}

\usepackage{amssymb}
\usepackage{amsmath}
\usepackage{bm}
\usepackage{graphicx}
\usepackage{color}
\usepackage[colorlinks=true,citecolor=blue,linkcolor=blue,urlcolor=blue]{hyperref}

\newcommand{\betaI}{$\beta$-(BEDT-TTF)$_{2}$I$_{3}$}
\newcommand{\NMR}{$^{13}$C NMR}

\begin{document}

\title{Pressure dependence of electronic inhomogeneity and spin correlations in the organic superconductor \betaI\ probed by $^{13}$C NMR}

\author{Hiroya Kumagai}
\altaffiliation[Present address: ]{Hokkaido Muroran Sakae High School, Muroran 050-0083, Japan}
\affiliation{Department of Condensed Matter Physics, Graduate School of Science, Hokkaido University, Sapporo 060-0810, Japan}
\author{Atsushi Kawamoto}
\affiliation{Department of Condensed Matter Physics, Graduate School of Science, Hokkaido University, Sapporo 060-0810, Japan}
\author{Yohei Saito}
\email[Contact author: ]{yoheisaito@mail.saitama-u.ac.jp}
\affiliation{Department of Condensed Matter Physics, Graduate School of Science, Hokkaido University, Sapporo 060-0810, Japan}
\affiliation{Graduate School of Science and Engineering, Saitama University, Saitama 338-8570, Japan}

\begin{abstract}
We investigated the normal states associated with the low- and high-$T_c$ superconducting states of \betaI, the first ambient-pressure superconductor in the BEDT-TTF family, by $^{13}$C NMR under pressure. Here, BEDT-TTF denotes bis(ethylene\-dithio)\-tetra\-thia\-fulvalene.
At ambient pressure, pronounced spectral broadening develops below the onset of the incommensurate superstructure near 175~K. The spin--spin relaxation rate exhibits a peak near 150~K, whose magnitude depends on the magnetic-field orientation. These observations suggest electronic inhomogeneity in the low-$T_c$ state. The spectral broadening is strongly suppressed under pressure, suggesting that the high-$T_c$ state is associated with reduced electronic inhomogeneity. In the high-$T_c$ state, the temperature dependences of the Knight shift and $(T_1T)^{-1}$ indicate Fermi-liquid behavior at low temperature. The enhanced Korringa factor decreases with increasing pressure and approaches unity at 1.2~GPa, where superconductivity is suppressed. Our results suggest that superconductivity in \betaI\ emerges from a Fermi-liquid state with appreciable antiferromagnetic correlations.
\end{abstract}

\maketitle

\section{Introduction}
\begin{figure}[b]
	\centering
	\includegraphics[width=7cm]{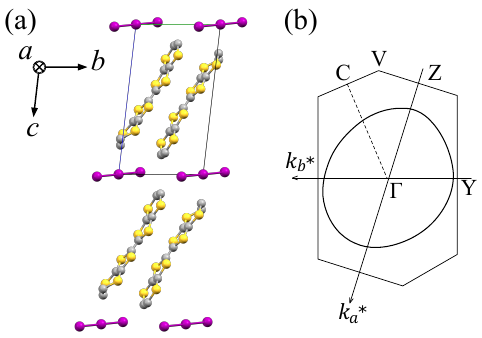}
	\caption{(a) Crystal structure of \betaI\ \cite{Leung1985}. The two BEDT-TTF molecules in each unit cell are related by inversion symmetry and are parallel to one another. The conducting $ab$ planes are perpendicular to the $c^*$ axis and are separated by I$_3$ anion sheets. (b) Fermi surface of \betaI, redrawn from Ref.~\cite{Mori1984}. The reciprocal-space axes are consistent with the crystallographic setting in (a) \cite{Leung1985}.}
	\label{fig:fig1}
\end{figure}

Organic conductors exhibit diverse electronic ground states, reflecting the interplay between molecular arrangement and electronic correlations \cite{Fukuyama2000}. The discovery of superconductivity in the quasi-one-dimensional organic conductor (TMTSF)$_2$PF$_6$, where TMTSF denotes tetra\-methyl\-tetra\-selena\-fulvalene, opened a new field of research on low-dimensional superconductivity \cite{Jerome1980}. The subsequent development of conductors based on bis(ethylene\-dithio)\-tetra\-thia\-fulvalene (BEDT-TTF or ET) extended this research from quasi-one-dimensional systems with open Fermi-surface sheets to quasi-two-dimensional systems \cite{Mori2016}. Among these materials, \betaI\ marked an important milestone as the first ambient-pressure superconductor in the BEDT-TTF family \cite{Yagubskii1984}. It has a layered crystal structure and a quasi-two-dimensional electronic structure with a closed Fermi-surface cross section in the conducting plane, as shown in Fig.~\ref{fig:fig1}(a) and (b) \cite{Leung1985,Mori1984}.

A characteristic feature of this material is the existence of two states with markedly different superconducting transition temperatures: a low-$T_c$ state at ambient pressure, with $T_c\simeq1.5$~K, and a high-$T_c$ state stabilized by applying modest pressure, with $T_c\simeq7$--$8$~K \cite{Murata1985}. The pressure-induced increase in $T_c$ is step-like, whereas a further increase in pressure suppresses superconductivity. Here, the terms low-$T_c$ and high-$T_c$ states refer to these distinct states of the material, including their normal states.

A structural distinction between the two states has been established by diffraction measurements. In the low-$T_c$ state, an incommensurate structural modulation with a wave vector $\bm{q}\simeq(0.08,0.27,0.205)$ in reciprocal-lattice units has been observed \cite{Emge1984,Nogami1986}. The modulation has been proposed to arise from coupling between the conformational degrees of freedom of the terminal ethylene groups of BEDT-TTF and lattice displacements \cite{Ravy1988}. In contrast, it has been reported to be absent in the high-$T_c$ state \cite{Schultz1986}. In addition, a previous $^{13}$C NMR study on powdered samples reported spectral broadening below approximately 180~K in the low-$T_c$ state, suggesting the development of electronic inhomogeneity at low temperatures \cite{Vainrub1992}. However, that study was limited to temperatures between 130~K and room temperature, leaving unresolved whether the observed NMR line broadening is of electronic origin and how the electronic state responds to pressure.

Understanding superconductivity in \betaI\ also requires clarifying the electronic correlations just above $T_c$ from which it emerges. In (TMTSF)$_2$PF$_6$, non-Fermi-liquid behavior above $T_c$ is associated with spin-density-wave (SDW) fluctuations, which enhance the nuclear spin--lattice relaxation rate divided by temperature, $(T_1T)^{-1}$, with decreasing temperature. This enhancement is suppressed by increasing pressure. At high pressures, where superconductivity is suppressed, $(T_1T)^{-1}$ becomes nearly temperature independent, suggesting a return to Fermi-liquid behavior. The connection between the emergence of Fermi-liquid behavior and the suppression of superconductivity suggests an important role for SDW fluctuations in superconductivity \cite{Kimura2011}. In contrast, the quasi-two-dimensional organic conductor $\kappa$-(BEDT-TTF)$_2$Cu(NCS)$_2$ exhibits Fermi-liquid behavior, with a temperature-independent $(T_1T)^{-1}$ just above $T_c$, while retaining appreciable antiferromagnetic correlations, as indicated by an enhanced Korringa factor \cite{Itaya2009}. The Korringa factor decreases with increasing pressure, indicating a weakening of antiferromagnetic correlations as the pressure approaches the value at which superconductivity is suppressed \cite{Itaya2009,Saito2016}. The related, more strongly dimerized salt $\beta^{\prime}$-(BEDT-TTF)$_2$ICl$_2$ exhibits superconductivity with $T_c = 14.2$~K under high pressure \cite{Taniguchi2003}. A mechanism involving SDW fluctuations has been proposed for superconductivity in this salt \cite{Kontani2003}. These contrasting examples motivate an investigation of whether superconductivity in \betaI\ emerges from an SDW-fluctuation regime, a correlated Fermi liquid, or a different electronic state.

Although macroscopic properties of \betaI\ have been investigated, systematic and detailed microscopic studies remain limited. \NMR\ serves as a powerful probe of the static and dynamic properties of conduction electrons. The linewidth and spin--spin relaxation rate probe the spatial distribution and slow fluctuations of the local magnetic fields, whereas the Knight shift and spin--lattice relaxation rate provide complementary information on the static spin susceptibility and low-energy spin fluctuations. In this study, we use a recently developed site-selective $^{13}$C NMR technique \cite{Hirose2012} on a single crystal of \betaI\ to examine whether the structural modulation is accompanied by electronic inhomogeneity and to probe spin correlations just above $T_c$.

\section{Experimental}
Single crystals of \betaI\ were synthesized by the electrochemical method \cite{Tokumoto1985}. One of the two central carbon sites in the BEDT-TTF molecule was enriched with $^{13}$\text{C} to avoid the Pake doublet in the NMR spectrum \cite{Pake1948}. The crystal orientation and structure of the sample were confirmed by X-ray diffraction (XRD) measurements.
 
\NMR\ measurements were performed in a static external field of 7~T. The NMR spectra were obtained by fast Fourier transformation (FFT) of an echo signal generated using a $\pi/2 - \pi$ pulse sequence. The typical $\pi/2$ pulse width was $2$--$2.5~\mu\mathrm{s}$. NMR shifts were referenced to tetra\-methyl\-silane (TMS), and the linewidths (full widths at half maximum) were determined by fitting the peaks with Lorentzian functions. The spin--lattice relaxation time $T_1$ was determined by the saturation recovery method. The spin--spin relaxation rate $T_2^{-1}$ is defined as the rate corresponding to Lorentz decay.

For measurements under pressure, a NiCrAl clamp cell was used with Daphne 7474 oil as the pressure medium. We corrected pressures using the resistivity of a wire made from lead at low temperatures. Because of the fragility of the single crystal, it was coated with STYCAST 1266 to prevent cracking under pressure. NMR measurements were performed at ambient pressure on both the bare and coated crystals and at 0.25, 0.45, and 1.2~GPa on the coated crystal over a temperature range of 1.6--210~K. The contribution of the pressure cell to the NMR shift was corrected for by comparing the NMR shifts measured at ambient pressure with and without the cell.

\section{Results and Discussion}
\subsection{Determination of hyperfine coupling tensor}
\begin{figure}[b]
	\centering
	\includegraphics[width=8.6cm]{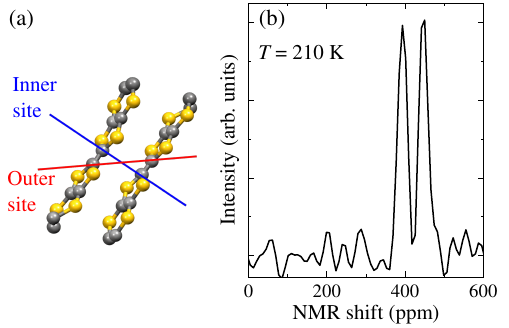}
	\caption{(a) Schematic of the two crystallographically independent $^{13}$C sites (inner and outer) in a dimer. (b) NMR spectrum showing two distinct peaks. The lower- and higher-frequency peaks correspond to sites A and B, respectively.}
	\label{fig:fig2}
\end{figure}
\begin{figure*}[t]
	\centering
	\includegraphics[width=17.5cm]{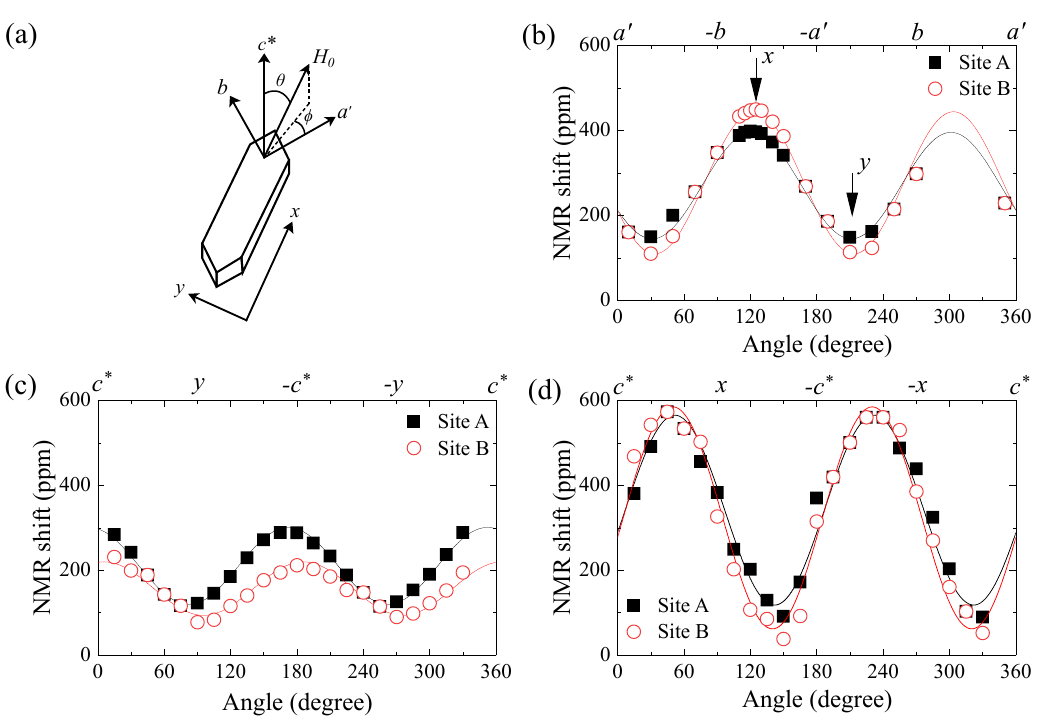}
	\caption{ (a) Crystal shape and crystallographic axes of \betaI. The $x$ and $y$ axes correspond to field orientations with large and small hyperfine coupling constants, respectively. The angular dependence of the NMR shift relative to TMS was measured at 210~K by rotating the sample about (b) the $c^{*}$ axis, (c) the $x$ axis, and (d) the $y$ axis.}
	\label{fig:fig3}
\end{figure*}
In the donor layer of \betaI, BEDT-TTF molecules form dimers, with the two molecules in each dimer related by inversion symmetry. As in $\kappa$-type salts \cite{Saito2016}, each dimer contains two crystallographically distinct $^{13}$C sites, referred to here as the inner and outer sites [Fig.~\ref{fig:fig2}(a)]. Indeed, we observed two NMR peaks corresponding to the inner and outer sites, as shown in Fig.~\ref{fig:fig2}(b). Hereafter, we refer to the sites corresponding to the lower- and higher-frequency peaks in Fig.~\ref{fig:fig2}(b) as sites A and B, respectively.
The NMR shift is expressed in tensor form $\overleftrightarrow{\delta}$, originating from the anisotropic $p_z$ orbital and can be written as
\begin{equation}
 \overleftrightarrow{\delta}
 = \overleftrightarrow{K}_{\mathrm{s}} + \overleftrightarrow{\sigma}
 = \overleftrightarrow{A} \chi_{\mathrm{s}} + \overleftrightarrow{\sigma},
 \label{eq:nmr-shift}
\end{equation}
where $\chi_{\mathrm{s}}$ is the spin susceptibility, $\overleftrightarrow{K}_{\mathrm{s}}$ is the Knight shift tensor, $\overleftrightarrow{A}$ is the hyperfine coupling tensor, and $\overleftrightarrow{\sigma}$ is the chemical shift tensor. To obtain information on the electronic states from NMR measurements, it is necessary to determine the hyperfine coupling tensor describing the hyperfine interaction between electron and nuclear spins.

Figure~\ref{fig:fig3}(a) shows the crystal shape and axes used in the experiment. The crystal shows a well-developed (001) face. The crystallographic coordinate system is defined by the $a^{\prime}$, $b$, and $c^{*}$ axes, with the positive $a^{\prime}$ direction taken along $\bm{b}\times\bm{c}^{*}$. The direction of the external magnetic field is represented by the unit column vector $\bm{h}$ in this coordinate system, with its orientation specified by the angles $\theta$ and $\phi$.
Using $\bm{h}$, the hyperfine coupling constant $A$ is given by
\begin{equation}
	A = \bm{h}^{T}
\begin{pmatrix}
	A_{a^{\prime}a^{\prime}} & A_{a^{\prime}b} & A_{a^{\prime}c^{*}} \\
	A_{ba^{\prime}} & A_{bb} & A_{bc^{*}} \\
	A_{c^{*}a^{\prime}} & A_{c^{*}b} & A_{c^{*}c^{*}}
\end{pmatrix}
	\bm{h},
	\label{hyperfineA}
\end{equation}
where $\bm{h} = (\sin\theta\cos\phi,\,\sin\theta\sin\phi,\,\cos\theta)^{T}$ is the unit vector along $H_0$, $\theta$ is the angle between $H_0$ and the $c^{*}$ axis, and $\phi$ is the angle between the projection of $H_0$ onto the $a^{\prime}b$ plane and the $a^{\prime}$ axis.

Figures~\ref{fig:fig3}(b)--(d) show the angular dependence of the NMR shift $\delta$ measured at 210~K and ambient pressure, well above the onset temperature of the incommensurate superstructure. The measurements were performed by rotating the sample about the $c^{*}$, $x$, and $y$ axes, respectively.
The NMR shift $\delta$ for a field along $\bm{h}$ is given by
\begin{equation}
\delta = \bm{h}^{T} \overleftrightarrow{\delta} \bm{h}.
\end{equation}

The tensors for sites A and B were determined as 
\begin{align}
	\overleftrightarrow{\delta^{\mathrm{A}}} &= 
	\begin{pmatrix}
		211(95) & 103(59) & -1(155) \\
		103(59) & 341(74) & 266(110) \\
		-1(155) & 266(110) & 302(70)
	\end{pmatrix} \, \text{(ppm)}, \\
	\overleftrightarrow{\delta^{\mathrm{B}}} &= 
	\begin{pmatrix}
		205(71) & 119(41) & 126(51) \\
		119(41) & 328(67) & 235(55) \\
		126(51) & 235(55) & 270(46)
	\end{pmatrix} \, \text{(ppm)}.
\end{align}

The chemical shift tensor primarily reflects the local electronic shielding at the central carbon sites and thus depends on the donor molecular structure. Therefore, the chemical shift tensor $\overleftrightarrow{\sigma}$ for \betaI\ can be calculated using the chemical shift tensor reported in the previous study~\cite{Kawai2009} as:
\begin{equation}
	\overleftrightarrow{\sigma} = 
	\begin{pmatrix}
		136 & -49 & -12 \\
		-49 & 113 & -26 \\
		-12 & -26 & 97
	\end{pmatrix} \, \text{(ppm)}.
\end{equation}

Thus, from Eq.~(1), we obtain the Knight shift tensors for sites A and B as follows:
\begin{align}
\overleftrightarrow{K_{\mathrm{s}}^{\mathrm{A}}} &=
	\begin{pmatrix}
		75(95) & 152(59) & 11(155) \\
		152(59) & 227(74) & 293(110) \\
		11(155) & 293(110) & 205(70)
	\end{pmatrix} \, \text{(ppm)}, \\[2ex]
\overleftrightarrow{K_{\mathrm{s}}^{\mathrm{B}}} &=
	\begin{pmatrix}
		69(71) & 167(41) & 138(51) \\
		167(41) & 214(67) & 261(55) \\
		138(51) & 261(55) & 173(46)
	\end{pmatrix} \, \text{(ppm)}.
\end{align}

Using the spin susceptibility $\chi_{\mathrm{s}}$ estimated as $4.3~\times~10^{-4}$ (emu/mol)~\cite{Miyagawa1997}, 
we evaluated the hyperfine coupling tensors for sites A and B as follows:
\begin{align}
	\overleftrightarrow{A^{\mathrm{A}}} &= 
	\begin{pmatrix}
		0.98(1.23) & 1.97(0.77) & 0.15(2.01) \\
		1.97(0.77) & 2.95(0.96) & 3.80(1.43) \\
		0.15(2.01) & 3.80(1.43) & 2.66(0.91)
		\end{pmatrix} \, (\mathrm{kOe}/\mu_{\mathrm{B}}), \label{eq:hyperfine-A} \\[2ex]
	\overleftrightarrow{A^{\mathrm{B}}} &= 
	\begin{pmatrix}
		0.90(0.92) & 2.17(0.53) & 1.80(0.66) \\
		2.17(0.53) & 2.78(0.87) & 3.39(0.71) \\
		1.80(0.66) & 3.39(0.71) & 2.25(0.60)
		\end{pmatrix} \, (\mathrm{kOe}/\mu_{\mathrm{B}}) \label{eq:hyperfine-B}.
\end{align}

\subsection{Electronic inhomogeneity and the effect of pressure}
\begin{figure}[t]
	\centering
	\includegraphics[width=8.6cm]{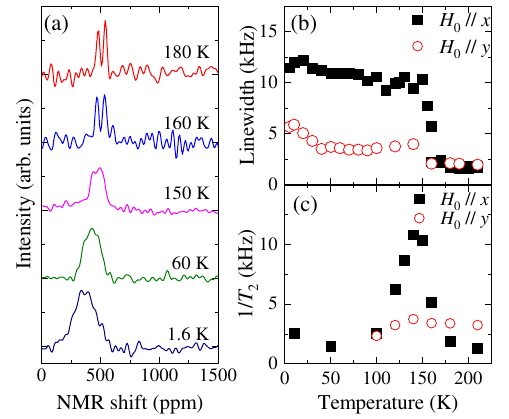}
	\caption{Temperature dependence of (a) the NMR spectra for $H_0 \parallel x$, (b) the linewidth, and (c) $T_2^{-1}$ at ambient pressure. The $x$ and $y$ field orientations correspond to large and small hyperfine coupling constants, respectively.}
	\label{fig:fig4}
\end{figure}

Figure~\ref{fig:fig4}(a) shows the temperature dependence of the NMR spectra at ambient pressure. While two clear peaks are observed above 160~K, drastic line broadening occurs below 150~K. Figure~\ref{fig:fig4}(b) shows the temperature dependence of the linewidth. Above 160~K, the linewidth is evaluated as the mean of the linewidths of the two distinct peaks. For $H_0 \parallel x$, the linewidth shows step-like broadening around 150~K, consistent with previous $^{13}$C NMR results for powdered samples \cite{Vainrub1992}. XRD studies have revealed an incommensurate superstructure below approximately 175~K \cite{Nogami1986}. A coupling between this structural modulation and the conformational degrees of freedom of the ethylene groups has been proposed \cite{Ravy1988}. These observations motivate us to examine whether the observed line broadening is associated with ethylene-group dynamics.


Generally, the NMR linewidth $\Delta \omega$ can be expressed as:
\begin{equation}
	\Delta \omega = \frac{2\pi}{T_2} + \gamma \Delta H,
  \label{eq:linewidth}
\end{equation}
where $\Delta \omega$ is the linewidth, $\gamma$ is the nuclear gyromagnetic ratio, and $\Delta H$ represents the inhomogeneity of the local magnetic field.
The spin--spin relaxation rate $T_2^{-1}$ probes slow fluctuations of the magnetic-field component parallel to the external field. To distinguish between the dynamic and static contributions to the linewidth, we measured the temperature dependence of $T_2^{-1}$.
The results are presented in Fig.~\ref{fig:fig4}(c). $T_2^{-1}$ shows a peak structure near 150~K for $H_0 \parallel x$, suggesting that ethylene-group motion freezes just below this temperature. These observations suggest that the line broadening is associated with the freezing of ethylene-group motion. We next examine whether the broadening arises simply from a distribution of local dipolar fields associated with the structural modulation or reflects spatial inhomogeneity in the conduction-electron system.
The hyperfine coupling constants for $H_0 \parallel x$ and $H_0 \parallel y$ are calculated from $\overleftrightarrow{A^{\mathrm{A}}}$ and $\overleftrightarrow{A^{\mathrm{B}}}$, as $A_{xx}^{\mathrm{A}} = 4.2~\mathrm{kOe}/\mu_{\mathrm{B}}$, $A_{yy}^{\mathrm{A}} = -0.24~\mathrm{kOe}/\mu_{\mathrm{B}}$, $A_{xx}^{\mathrm{B}} = 4.2~\mathrm{kOe}/\mu_{\mathrm{B}}$, and $A_{yy}^{\mathrm{B}} = -0.52~\mathrm{kOe}/\mu_{\mathrm{B}}$.
Spin--spin relaxation is attributed to either direct magnetic fluctuations from the nuclear magnetic moments of protons in the ethylene group or an indirect interaction with conduction electrons modulated by the ethylene conformation \cite{Kuwata2011,Matsumoto2014}. In the former case, the relaxation rate $T_2^{-1}$ is expected to be less anisotropic. In the latter case, however, $T_2^{-1}$ should depend on the hyperfine coupling constant and exhibit anisotropy. 

Indeed, $\kappa$-(BEDT-TTF)$_2$Cu(NCS)$_2$ shows such anisotropy in $T_2^{-1}$, suggesting a strong indirect coupling between ethylene motion and the conduction electrons \cite{Kuwata2011}.
If spin--spin relaxation in \betaI\ occurs mainly through indirect coupling via conduction electrons, $T_2^{-1}$ is expected to depend on the orientation of the external magnetic field. Since $T_2^{-1}$ is driven by magnetic fluctuations parallel to the external field, it is expected to be proportional to $A_{\parallel}^{2}$, where $A_{\parallel}$ is the hyperfine coupling constant for the external field direction.

\begin{figure}[b]
	\centering
	\includegraphics[width=8.6cm]{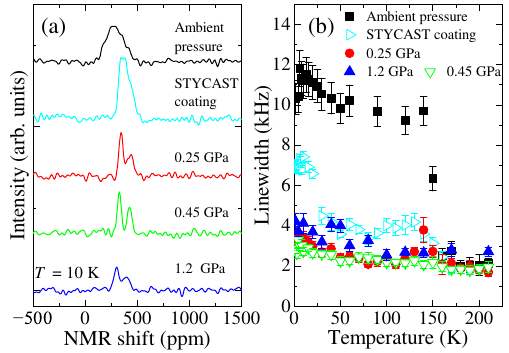}
  \caption{(a) $^{13}$C NMR spectra at 10~K for $H_0 \parallel x$. (b) Temperature dependence of the NMR linewidth for the bare crystal at ambient pressure, for the STYCAST-coated crystal, and at pressures of 0.25, 0.45, and 1.2~GPa.}
	\label{fig:fig5}
\end{figure}
The enhancement of $T_2^{-1}$ around 150~K is much more pronounced for $H_0 \parallel x$ than for $H_0 \parallel y$. This anisotropy is consistent with the larger hyperfine coupling constant for $H_0 \parallel x$ and supports an indirect relaxation mechanism involving conduction electrons. These results suggest that the motion of the ethylene groups is coupled to the conduction electrons in \betaI, as in $\kappa$-(BEDT-TTF)$_2$Cu(NCS)$_2$ \cite{Kuwata2011}.

Below 100~K, $T_2^{-1}$ decreases to about 2.5~kHz, suggesting that ethylene-group motion is frozen and that the local-field inhomogeneity $\Delta H$ at the $^{13}$C nuclei contributes predominantly to the linewidth, according to Eq.~\eqref{eq:linewidth}. The anisotropy of $T_2^{-1}$ suggests a coupling between conduction electrons and ethylene dynamics. Thus, the linewidth broadening is likely due to electronic inhomogeneity.
Spatial inhomogeneity in the conduction-electron system modulates the density of states on the BEDT-TTF molecules, giving rise to a distribution of local spin susceptibilities with a width $\Delta\chi_{\mathrm{s}}$. Combining Eqs.~\eqref{eq:nmr-shift} and \eqref{eq:linewidth}, the width of this local-field distribution is given by $\Delta H = |A|H_0\Delta\chi_{\mathrm{s}}$.
The linewidth is significantly greater for $H_0\parallel x$ (larger hyperfine coupling) than for $H_0\parallel y$ (smaller hyperfine coupling). This correlation between the linewidth and the hyperfine coupling constant suggests spatial inhomogeneity in the conduction-electron system. Our experimental results demonstrate that the emergence of the superstructure associated with the ethylene groups induces electronic inhomogeneity. This electronic inhomogeneity is characteristic of the low-$T_c$ state.

If electronic inhomogeneity suppresses $T_c$ in the low-$T_c$ state, the emergence of the high-$T_c$ state is expected to be associated with reduced electronic inhomogeneity. To investigate this, we measured the pressure dependence of the NMR spectra. Figure~\ref{fig:fig5}(a) shows the NMR spectra at 10~K under the various measurement conditions. The coated crystal exhibited a single broad peak, as did the bare crystal at ambient pressure, whereas two distinct peaks were resolved under applied pressure.

\begin{figure}[b]
  \centering
  \includegraphics[width=8.6cm]{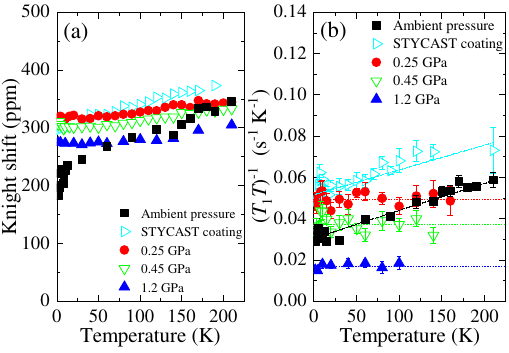}
  \caption{Temperature dependence of (a) the Knight shift $K_{\mathrm{s}}$ and (b) $(T_1T)^{-1}$. The dashed lines are guides to the eye. Measurements were performed for $H_0 \parallel x$.}
  \label{fig:fig6}
\end{figure}
Figure~\ref{fig:fig5}(b) shows the temperature dependence of the linewidth at each pressure. Both the bare crystal at ambient pressure and the STYCAST-coated crystal exhibit pronounced broadening, although the broadening is weaker in the coated crystal. This may be because the thermal-expansion mismatch between STYCAST and the sample exerts a small pressure or mechanical stress on the sample. In contrast, the linewidth broadening is strongly suppressed at 0.25, 0.45, and 1.2~GPa, where the low-temperature linewidths are comparable to those at 200~K. These results indicate that pressure suppresses the electronic inhomogeneity.
Together with the reported absence of the superstructure in the high-$T_c$ state \cite{Schultz1986}, these findings support the interpretation that the superstructure suppresses $T_c$ in the low-$T_c$ state by inducing electronic inhomogeneity.

Although the present study establishes that superlattice formation is associated with the freezing of the ethylene groups, previous structural studies have suggested that $\mathrm{C{-}H{\cdot}{\cdot}{\cdot}I}$ interactions between the ethylene groups and the I$_3^-$ ions may play a role in this process~\cite{Leung1985,Ravy1988}. To clarify the underlying mechanism, complementary investigations of the state of the I$_3^-$ ions are necessary.
\subsection{Electronic correlations under pressure}
\begin{figure}[b]
  \centering
  \includegraphics[width=8.6cm]{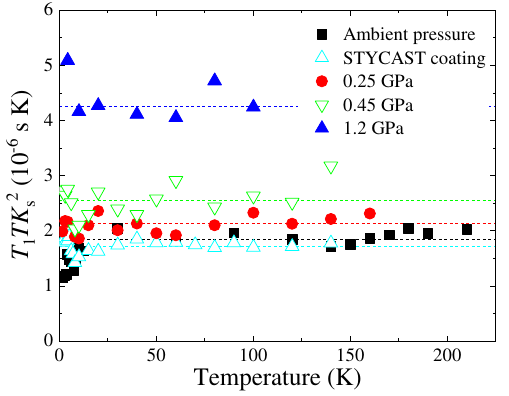}
  \caption{Temperature dependence of $T_1 T K_{\mathrm{s}}^2$. The dashed lines are guides to the eye.}
  \label{fig:fig7}
\end{figure}
To investigate the intrinsic electronic state of \betaI\ when electronic inhomogeneity is suppressed, we examine the Knight shift $K_{\mathrm{s}}$, which probes the microscopic spin susceptibility at the molecular sites, and the spin--lattice relaxation rate $T_1^{-1}$, which probes spin dynamics. Figure~\ref{fig:fig6} shows the temperature dependences of the Knight shift $K_{\mathrm{s}}$ and $(T_1T)^{-1}$, averaged over the A and B sites, for $H_0\parallel x$ at each pressure. At ambient pressure, $(T_1T)^{-1}$ decreases gradually with decreasing temperature. $K_{\mathrm{s}}$ shows a shoulder-like feature near 150~K, coinciding with the emergence of the electronic inhomogeneity. In addition, a steep decrease in $K_{\mathrm{s}}$ is observed below 20~K. At comparable temperatures, previous measurements at ambient pressure revealed a specific-heat anomaly at $T^*=22.25$~K~\cite{Fortune1992}
and an anomaly in the Hall coefficient near 20~K~\cite{Murata1989}.

For the STYCAST-coated crystal, both $K_{\mathrm{s}}$ and $(T_1T)^{-1}$ exhibit more gradual temperature dependences, with the shoulder-like feature around 150~K and the steep decrease below 20~K in $K_{\mathrm{s}}$ becoming less pronounced. Under pressure, $K_{\mathrm{s}}$ and $(T_1T)^{-1}$ become nearly temperature independent at low temperatures.

Figure~\ref{fig:fig7} shows the temperature dependence of $T_1 T K_{\mathrm{s}}^2$. Except below 20~K at ambient pressure, $T_1 T K_{\mathrm{s}}^2$ remains nearly temperature independent at all pressures, suggesting Fermi-liquid behavior even below 8~K in the high-$T_c$ region. The quasi-one-dimensional organic conductor (TMTSF)$_2$PF$_6$ shows non-Fermi-liquid behavior associated with SDW fluctuations above $T_c$ \cite{Kimura2011}. This behavior clearly differs from that of \betaI\ under pressure, suggesting that the origin of superconductivity in \betaI\ differs from that in (TMTSF)$_2$PF$_6$.

\begin{figure}[b]
  \centering
  \includegraphics[width=8.6cm]{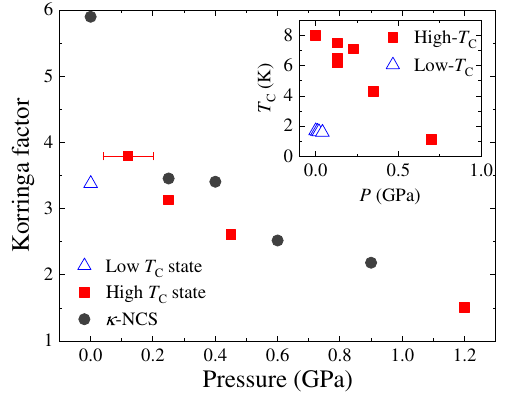}
  \caption{Pressure dependence of the Korringa factor $\mathcal{K}$. The inset shows the pressure dependence of $T_c$ for the high- and low-$T_c$ states, as reported in Ref.~\cite{Murata1985}. The data for $\kappa$-(BEDT-TTF)$_2$Cu(NCS)$_2$ ($\kappa$-NCS) are from Ref.~\cite{Saito2016}.}
  \label{fig:fig8}
\end{figure}
To quantify electronic correlations, we evaluate the Korringa factor $\mathcal{K}$ using the following relation:
\begin{equation}
  T_1 T K_{\mathrm{s}}^2
  = F \mathcal{K}^{-1}
    \frac{\hbar}{4\pi k_{\mathrm{B}}}
    \left(\frac{\gamma_e}{\gamma_n}\right)^2,
\end{equation}
where $F$ is a form factor due to the anisotropic hyperfine coupling constant, and $\gamma_e$ and $\gamma_n$ are the gyromagnetic ratios of electrons and $^{13}$C nuclei, respectively. The form factor is given by $F=2A_{\parallel}^{2}/A_{\perp}^{2}$, where $A_{\parallel}$ and $A_{\perp}$ are the principal values of the hyperfine coupling tensor parallel and perpendicular to the magnetic field, respectively \cite{Kawamoto1995,Kimura2011}. Using the above expression for $F$ and the hyperfine coupling tensors given in Eqs.~\eqref{eq:hyperfine-A} and \eqref{eq:hyperfine-B}, we estimate $F=1.6$. If $\mathcal{K}=1$, the system is regarded as a simple metal. $\mathcal{K}<1$ is regarded as indicative of ferromagnetic correlations, whereas $\mathcal{K}>1$ is indicative of antiferromagnetic correlations.

Figure~\ref{fig:fig8} shows the pressure dependence of the Korringa factor for \betaI, together with the data for $\kappa$-(BEDT-TTF)$_2$Cu(NCS)$_2$ reported in Ref.~\cite{Saito2016}. The inset shows the pressure dependence of $T_c$, as reported in Ref.~\cite{Murata1985}. In the high-$T_c$ state, $\mathcal{K}$ decreases with increasing pressure, as does $T_c$, and approaches the uncorrelated-metal reference of unity at 1.2~GPa, where superconductivity is suppressed.
This pressure evolution, together with the Fermi-liquid behavior, resembles that of $\kappa$-(BEDT-TTF)$_2$Cu(NCS)$_2$, in which the Korringa factor decreases with increasing pressure, as shown in Fig.~\ref{fig:fig8} \cite{Itaya2009}. These results support a connection between superconductivity in \betaI\ and antiferromagnetic electronic correlations in a correlated Fermi-liquid regime, as in $\kappa$-(BEDT-TTF)$_2$Cu(NCS)$_2$. Thus, stronger antiferromagnetic correlations may enhance $T_c$ in both salts.

In terms of Fermi-surface topology, \betaI\ has a single closed quasi-two-dimensional component \cite{Mori1984}, whereas $\kappa$-(BEDT-TTF)$_2$Cu(NCS)$_2$ has both a closed quasi-two-dimensional pocket and open quasi-one-dimensional sheets \cite{Oshima1988}. The presence of a closed quasi-two-dimensional component and the similar pressure dependence of the Korringa factor in both salts suggest that electrons on the closed quasi-two-dimensional Fermi-surface component contribute to superconductivity.

\section{Summary}
We performed NMR measurements at ambient and elevated pressures to examine how pressure affects electronic inhomogeneity and spin correlations in $\beta$-(BEDT-TTF)$_2$I$_3$ utilizing recently developed site-selective $^{13}$C NMR. In the low-$T_c$ state, pronounced spectral broadening and a peak in $T_2^{-1}$ that depends on the field orientation are observed near 150~K. The correlation between the hyperfine coupling constant and the static linewidth below 150~K indicates spatial inhomogeneity in the conduction-electron system. The suppression of the line broadening under pressure suggests that the electronic inhomogeneity associated with the incommensurate superstructure contributes to the lower $T_c$ of this state.

In the pressure-stabilized high-$T_c$ state, the Knight shift and $(T_1T)^{-1}$ are nearly temperature independent below 100~K, suggesting Fermi-liquid behavior, whereas (TMTSF)$_2$PF$_6$ shows non-Fermi-liquid behavior associated with SDW fluctuations. The Korringa factor for \betaI\ decreases from 3.2 at 0.25~GPa to nearly unity at 1.2~GPa, where superconductivity is suppressed. The decrease in the Korringa factor with pressure is similar to that observed in $\kappa$-(BEDT-TTF)$_2$Cu(NCS)$_2$. This pressure dependence supports a link between superconductivity in the high-$T_c$ state and antiferromagnetic spin correlations.

\begin{acknowledgments}
We thank Dongho Yoon and Takuya Kobayashi for fruitful discussions.
\end{acknowledgments}


\begin{thebibliography}{28}%
\makeatletter
\providecommand \@ifxundefined [1]{%
 \@ifx{#1\undefined}
}%
\providecommand \@ifnum [1]{%
 \ifnum #1\expandafter \@firstoftwo
 \else \expandafter \@secondoftwo
 \fi
}%
\providecommand \@ifx [1]{%
 \ifx #1\expandafter \@firstoftwo
 \else \expandafter \@secondoftwo
 \fi
}%
\providecommand \natexlab [1]{#1}%
\providecommand \enquote  [1]{``#1''}%
\providecommand \bibnamefont  [1]{#1}%
\providecommand \bibfnamefont [1]{#1}%
\providecommand \citenamefont [1]{#1}%
\providecommand \href@noop [0]{\@secondoftwo}%
\providecommand \href [0]{\begingroup \@sanitize@url \@href}%
\providecommand \@href[1]{\@@startlink{#1}\@@href}%
\providecommand \@@href[1]{\endgroup#1\@@endlink}%
\providecommand \@sanitize@url [0]{\catcode `\\12\catcode `\$12\catcode
  `\&12\catcode `\#12\catcode `\^12\catcode `\_12\catcode `\%12\relax}%
\providecommand \@@startlink[1]{}%
\providecommand \@@endlink[0]{}%
\providecommand \url  [0]{\begingroup\@sanitize@url \@url }%
\providecommand \@url [1]{\endgroup\@href {#1}{\urlprefix }}%
\providecommand \urlprefix  [0]{URL }%
\providecommand \Eprint [0]{\href }%
\providecommand \doibase [0]{https://doi.org/}%
\providecommand \selectlanguage [0]{\@gobble}%
\providecommand \bibinfo  [0]{\@secondoftwo}%
\providecommand \bibfield  [0]{\@secondoftwo}%
\providecommand \translation [1]{[#1]}%
\providecommand \BibitemOpen [0]{}%
\providecommand \bibitemStop [0]{}%
\providecommand \bibitemNoStop [0]{.\EOS\space}%
\providecommand \EOS [0]{\spacefactor3000\relax}%
\providecommand \BibitemShut  [1]{\csname bibitem#1\endcsname}%
\let\auto@bib@innerbib\@empty
\bibitem [{\citenamefont {Fukuyama}\ \emph {et~al.}(2000)\citenamefont
  {Fukuyama}, \citenamefont {Seo},\ and\ \citenamefont {Kino}}]{Fukuyama2000}%
  \BibitemOpen
  \bibfield  {author} {\bibinfo {author} {\bibfnamefont {H.}~\bibnamefont
  {Fukuyama}}, \bibinfo {author} {\bibfnamefont {H.}~\bibnamefont {Seo}},\ and\
  \bibinfo {author} {\bibfnamefont {H.}~\bibnamefont {Kino}},\ }\bibfield
  {title} {\bibinfo {title} {Interplay between structure and electronic
  properties in organic conductors},\ }\href
  {https://doi.org/10.1016/S0921-4526(99)01837-2} {\bibfield  {journal}
  {\bibinfo  {journal} {Physica B}\ }\textbf {\bibinfo {volume} {280}},\
  \bibinfo {pages} {462} (\bibinfo {year} {2000})}\BibitemShut {NoStop}%
\bibitem [{\citenamefont {J{\'e}rome}\ \emph {et~al.}(1980)\citenamefont
  {J{\'e}rome}, \citenamefont {Mazaud}, \citenamefont {Ribault},\ and\
  \citenamefont {Bechgaard}}]{Jerome1980}%
  \BibitemOpen
  \bibfield  {author} {\bibinfo {author} {\bibfnamefont {D.}~\bibnamefont
  {J{\'e}rome}}, \bibinfo {author} {\bibfnamefont {A.}~\bibnamefont {Mazaud}},
  \bibinfo {author} {\bibfnamefont {M.}~\bibnamefont {Ribault}},\ and\ \bibinfo
  {author} {\bibfnamefont {K.}~\bibnamefont {Bechgaard}},\ }\bibfield  {title}
  {\bibinfo {title} {Superconductivity in a synthetic organic conductor
  ({TMTSF})$_2${PF}$_6$},\ }\href
  {https://doi.org/10.1051/jphyslet:0198000410409500} {\bibfield  {journal}
  {\bibinfo  {journal} {J. Phys. Lett. (Paris)}\ }\textbf {\bibinfo {volume}
  {41}},\ \bibinfo {pages} {L95} (\bibinfo {year} {1980})}\BibitemShut
  {NoStop}%
\bibitem [{\citenamefont {Mori}(2016)}]{Mori2016}%
  \BibitemOpen
  \bibfield  {author} {\bibinfo {author} {\bibfnamefont {T.}~\bibnamefont
  {Mori}},\ }\bibfield  {title} {\bibinfo {title} {Principles that govern
  electronic transport in organic conductors and transistors},\ }\href
  {https://doi.org/10.1246/bcsj.20160110} {\bibfield  {journal} {\bibinfo
  {journal} {Bull. Chem. Soc. Jpn.}\ }\textbf {\bibinfo {volume} {89}},\
  \bibinfo {pages} {973} (\bibinfo {year} {2016})}\BibitemShut {NoStop}%
\bibitem [{\citenamefont {Yagubskii}\ \emph {et~al.}(1984)\citenamefont
  {Yagubskii}, \citenamefont {Shchegolev}, \citenamefont {Laukhin},
  \citenamefont {Kononovich}, \citenamefont {Kartsovnik}, \citenamefont
  {Zvarykina},\ and\ \citenamefont {Buravov}}]{Yagubskii1984}%
  \BibitemOpen
  \bibfield  {author} {\bibinfo {author} {\bibfnamefont {E.~B.}\ \bibnamefont
  {Yagubskii}}, \bibinfo {author} {\bibfnamefont {I.~F.}\ \bibnamefont
  {Shchegolev}}, \bibinfo {author} {\bibfnamefont {V.~N.}\ \bibnamefont
  {Laukhin}}, \bibinfo {author} {\bibfnamefont {P.~A.}\ \bibnamefont
  {Kononovich}}, \bibinfo {author} {\bibfnamefont {M.~V.}\ \bibnamefont
  {Kartsovnik}}, \bibinfo {author} {\bibfnamefont {A.~V.}\ \bibnamefont
  {Zvarykina}},\ and\ \bibinfo {author} {\bibfnamefont {L.~I.}\ \bibnamefont
  {Buravov}},\ }\bibfield  {title} {\bibinfo {title} {Normal-pressure
  superconductivity in an organic metal ({BEDT-TTF})$_2${I}$_3$},\ }\href
  {http://jetpletters.ru/ps/1263/article_19103.shtml} {\bibfield  {journal}
  {\bibinfo  {journal} {JETP Lett.}\ }\textbf {\bibinfo {volume} {39}},\
  \bibinfo {pages} {12} (\bibinfo {year} {1984})}\BibitemShut {NoStop}%
\bibitem [{\citenamefont {Leung}\ \emph {et~al.}(1985)\citenamefont {Leung},
  \citenamefont {Emge}, \citenamefont {Beno}, \citenamefont {Wang},
  \citenamefont {Williams}, \citenamefont {Petricek},\ and\ \citenamefont
  {Coppens}}]{Leung1985}%
  \BibitemOpen
  \bibfield  {author} {\bibinfo {author} {\bibfnamefont {P.~C.~W.}\
  \bibnamefont {Leung}}, \bibinfo {author} {\bibfnamefont {T.~J.}\ \bibnamefont
  {Emge}}, \bibinfo {author} {\bibfnamefont {M.~A.}\ \bibnamefont {Beno}},
  \bibinfo {author} {\bibfnamefont {H.~H.}\ \bibnamefont {Wang}}, \bibinfo
  {author} {\bibfnamefont {J.~M.}\ \bibnamefont {Williams}}, \bibinfo {author}
  {\bibfnamefont {V.}~\bibnamefont {Petricek}},\ and\ \bibinfo {author}
  {\bibfnamefont {P.}~\bibnamefont {Coppens}},\ }\bibfield  {title} {\bibinfo
  {title} {Novel structural modulation in the ambient-pressure sulfur-based
  organic superconductor {$\beta$}-({BEDT-TTF})$_2${I}$_3$: Origin and effects
  on its electrical conductivity},\ }\href
  {https://doi.org/10.1021/ja00308a007} {\bibfield  {journal} {\bibinfo
  {journal} {J. Am. Chem. Soc.}\ }\textbf {\bibinfo {volume} {107}},\ \bibinfo
  {pages} {6184} (\bibinfo {year} {1985})}\BibitemShut {NoStop}%
\bibitem [{\citenamefont {Mori}\ \emph {et~al.}(1984)\citenamefont {Mori},
  \citenamefont {Kobayashi}, \citenamefont {Sasaki}, \citenamefont {Kobayashi},
  \citenamefont {Saito},\ and\ \citenamefont {Inokuchi}}]{Mori1984}%
  \BibitemOpen
  \bibfield  {author} {\bibinfo {author} {\bibfnamefont {T.}~\bibnamefont
  {Mori}}, \bibinfo {author} {\bibfnamefont {A.}~\bibnamefont {Kobayashi}},
  \bibinfo {author} {\bibfnamefont {Y.}~\bibnamefont {Sasaki}}, \bibinfo
  {author} {\bibfnamefont {H.}~\bibnamefont {Kobayashi}}, \bibinfo {author}
  {\bibfnamefont {G.}~\bibnamefont {Saito}},\ and\ \bibinfo {author}
  {\bibfnamefont {H.}~\bibnamefont {Inokuchi}},\ }\bibfield  {title} {\bibinfo
  {title} {Band structures of two types of ({BEDT-TTF})$_2${I}$_3$},\ }\href
  {https://doi.org/10.1246/cl.1984.957} {\bibfield  {journal} {\bibinfo
  {journal} {Chem. Lett.}\ }\textbf {\bibinfo {volume} {13}},\ \bibinfo {pages}
  {957} (\bibinfo {year} {1984})}\BibitemShut {NoStop}%
\bibitem [{\citenamefont {Murata}\ \emph {et~al.}(1985)\citenamefont {Murata},
  \citenamefont {Tokumoto}, \citenamefont {Anzai}, \citenamefont {Bando},
  \citenamefont {Saito}, \citenamefont {Kajimura},\ and\ \citenamefont
  {Ishiguro}}]{Murata1985}%
  \BibitemOpen
  \bibfield  {author} {\bibinfo {author} {\bibfnamefont {K.}~\bibnamefont
  {Murata}}, \bibinfo {author} {\bibfnamefont {M.}~\bibnamefont {Tokumoto}},
  \bibinfo {author} {\bibfnamefont {H.}~\bibnamefont {Anzai}}, \bibinfo
  {author} {\bibfnamefont {H.}~\bibnamefont {Bando}}, \bibinfo {author}
  {\bibfnamefont {G.}~\bibnamefont {Saito}}, \bibinfo {author} {\bibfnamefont
  {K.}~\bibnamefont {Kajimura}},\ and\ \bibinfo {author} {\bibfnamefont
  {T.}~\bibnamefont {Ishiguro}},\ }\bibfield  {title} {\bibinfo {title}
  {Pressure phase diagram of the organic superconductor
  {$\beta$}-({BEDT-TTF})$_2${I}$_3$},\ }\href
  {https://doi.org/10.1143/JPSJ.54.2084} {\bibfield  {journal} {\bibinfo
  {journal} {J. Phys. Soc. Jpn.}\ }\textbf {\bibinfo {volume} {54}},\ \bibinfo
  {pages} {2084} (\bibinfo {year} {1985})}\BibitemShut {NoStop}%
\bibitem [{\citenamefont {Emge}\ \emph {et~al.}(1984)\citenamefont {Emge},
  \citenamefont {Leung}, \citenamefont {Beno}, \citenamefont {Schultz},
  \citenamefont {Wang}, \citenamefont {Sowa},\ and\ \citenamefont
  {Williams}}]{Emge1984}%
  \BibitemOpen
  \bibfield  {author} {\bibinfo {author} {\bibfnamefont {T.~J.}\ \bibnamefont
  {Emge}}, \bibinfo {author} {\bibfnamefont {P.~C.~W.}\ \bibnamefont {Leung}},
  \bibinfo {author} {\bibfnamefont {M.~A.}\ \bibnamefont {Beno}}, \bibinfo
  {author} {\bibfnamefont {A.~J.}\ \bibnamefont {Schultz}}, \bibinfo {author}
  {\bibfnamefont {H.~H.}\ \bibnamefont {Wang}}, \bibinfo {author}
  {\bibfnamefont {L.~M.}\ \bibnamefont {Sowa}},\ and\ \bibinfo {author}
  {\bibfnamefont {J.~M.}\ \bibnamefont {Williams}},\ }\bibfield  {title}
  {\bibinfo {title} {Neutron and x-ray diffraction evidence for a structural
  phase transition in the sulfur-based ambient-pressure organic superconductor
  bis(ethylenedithio)tetrathiafulvalene triiodide},\ }\href
  {https://doi.org/10.1103/PhysRevB.30.6780} {\bibfield  {journal} {\bibinfo
  {journal} {Phys. Rev. B}\ }\textbf {\bibinfo {volume} {30}},\ \bibinfo
  {pages} {6780} (\bibinfo {year} {1984})}\BibitemShut {NoStop}%
\bibitem [{\citenamefont {Nogami}\ \emph {et~al.}(1986)\citenamefont {Nogami},
  \citenamefont {Kagoshima}, \citenamefont {Sugano},\ and\ \citenamefont
  {Saito}}]{Nogami1986}%
  \BibitemOpen
  \bibfield  {author} {\bibinfo {author} {\bibfnamefont {Y.}~\bibnamefont
  {Nogami}}, \bibinfo {author} {\bibfnamefont {S.}~\bibnamefont {Kagoshima}},
  \bibinfo {author} {\bibfnamefont {T.}~\bibnamefont {Sugano}},\ and\ \bibinfo
  {author} {\bibfnamefont {G.}~\bibnamefont {Saito}},\ }\bibfield  {title}
  {\bibinfo {title} {X-ray evidence for structural changes in the organic
  conductors {$\alpha$}-({BEDT-TTF})$_2${I}$_3$,
  {$\alpha$}-({BEDT-TTF})$_2${IBr}$_2$, and
  {$\beta$}-({BEDT-TTF})$_2${I}$_3$},\ }\href
  {https://doi.org/10.1016/0379-6779(86)90173-6} {\bibfield  {journal}
  {\bibinfo  {journal} {Synth. Met.}\ }\textbf {\bibinfo {volume} {16}},\
  \bibinfo {pages} {367} (\bibinfo {year} {1986})}\BibitemShut {NoStop}%
\bibitem [{\citenamefont {Ravy}\ \emph {et~al.}(1988)\citenamefont {Ravy},
  \citenamefont {Moret},\ and\ \citenamefont {Pouget}}]{Ravy1988}%
  \BibitemOpen
  \bibfield  {author} {\bibinfo {author} {\bibfnamefont {S.}~\bibnamefont
  {Ravy}}, \bibinfo {author} {\bibfnamefont {R.}~\bibnamefont {Moret}},\ and\
  \bibinfo {author} {\bibfnamefont {J.~P.}\ \bibnamefont {Pouget}},\ }\bibfield
   {title} {\bibinfo {title} {Explanation of the phase diagram of
  {$\beta$}-di[bis(ethylenedithio) tetrathiafulvalene]triiodide based on the
  two configurations of the organic molecule},\ }\href
  {https://doi.org/10.1103/PhysRevB.38.4469} {\bibfield  {journal} {\bibinfo
  {journal} {Phys. Rev. B}\ }\textbf {\bibinfo {volume} {38}},\ \bibinfo
  {pages} {4469} (\bibinfo {year} {1988})}\BibitemShut {NoStop}%
\bibitem [{\citenamefont {Schultz}\ \emph {et~al.}(1986)\citenamefont
  {Schultz}, \citenamefont {Beno}, \citenamefont {Wang},\ and\ \citenamefont
  {Williams}}]{Schultz1986}%
  \BibitemOpen
  \bibfield  {author} {\bibinfo {author} {\bibfnamefont {A.~J.}\ \bibnamefont
  {Schultz}}, \bibinfo {author} {\bibfnamefont {M.~A.}\ \bibnamefont {Beno}},
  \bibinfo {author} {\bibfnamefont {H.~H.}\ \bibnamefont {Wang}},\ and\
  \bibinfo {author} {\bibfnamefont {J.~M.}\ \bibnamefont {Williams}},\
  }\bibfield  {title} {\bibinfo {title} {Neutron-diffraction evidence for
  ordering in the high-{$T_c$} phase of
  {$\beta$}-di[bis(ethylenedithio)tetrathiafulvalene]triiodide
  [{$\beta^{*}$}-({ET})$_2${I}$_3$]},\ }\href
  {https://doi.org/10.1103/PhysRevB.33.7823} {\bibfield  {journal} {\bibinfo
  {journal} {Phys. Rev. B}\ }\textbf {\bibinfo {volume} {33}},\ \bibinfo
  {pages} {7823} (\bibinfo {year} {1986})}\BibitemShut {NoStop}%
\bibitem [{\citenamefont {Vainrub}\ \emph {et~al.}(1992)\citenamefont
  {Vainrub}, \citenamefont {Vija}, \citenamefont {Lippmaa}, \citenamefont
  {Prigodin}, \citenamefont {Beha},\ and\ \citenamefont
  {Mehring}}]{Vainrub1992}%
  \BibitemOpen
  \bibfield  {author} {\bibinfo {author} {\bibfnamefont {A.}~\bibnamefont
  {Vainrub}}, \bibinfo {author} {\bibfnamefont {S.}~\bibnamefont {Vija}},
  \bibinfo {author} {\bibfnamefont {E.}~\bibnamefont {Lippmaa}}, \bibinfo
  {author} {\bibfnamefont {V.}~\bibnamefont {Prigodin}}, \bibinfo {author}
  {\bibfnamefont {R.}~\bibnamefont {Beha}},\ and\ \bibinfo {author}
  {\bibfnamefont {M.}~\bibnamefont {Mehring}},\ }\bibfield  {title} {\bibinfo
  {title} {{NMR} evidence of weak {Anderson} localization in the organic
  superconductor {$\beta_L$}-({ET})$_2${I}$_3$},\ }\href
  {https://doi.org/10.1103/PhysRevLett.69.3116} {\bibfield  {journal} {\bibinfo
   {journal} {Phys. Rev. Lett.}\ }\textbf {\bibinfo {volume} {69}},\ \bibinfo
  {pages} {3116} (\bibinfo {year} {1992})}\BibitemShut {NoStop}%
\bibitem [{\citenamefont {Kimura}\ \emph {et~al.}(2011)\citenamefont {Kimura},
  \citenamefont {Misawa},\ and\ \citenamefont {Kawamoto}}]{Kimura2011}%
  \BibitemOpen
  \bibfield  {author} {\bibinfo {author} {\bibfnamefont {Y.}~\bibnamefont
  {Kimura}}, \bibinfo {author} {\bibfnamefont {M.}~\bibnamefont {Misawa}},\
  and\ \bibinfo {author} {\bibfnamefont {A.}~\bibnamefont {Kawamoto}},\
  }\bibfield  {title} {\bibinfo {title} {Correlation between non-{Fermi}-liquid
  behavior and antiferromagnetic fluctuations in ({TMTSF})$_2${PF}$_6$ observed
  using $^{13}${C}-{NMR} spectroscopy},\ }\href
  {https://doi.org/10.1103/PhysRevB.84.045123} {\bibfield  {journal} {\bibinfo
  {journal} {Phys. Rev. B}\ }\textbf {\bibinfo {volume} {84}},\ \bibinfo
  {pages} {045123} (\bibinfo {year} {2011})}\BibitemShut {NoStop}%
\bibitem [{\citenamefont {Itaya}\ \emph {et~al.}(2009)\citenamefont {Itaya},
  \citenamefont {Eto}, \citenamefont {Kawamoto},\ and\ \citenamefont
  {Taniguchi}}]{Itaya2009}%
  \BibitemOpen
  \bibfield  {author} {\bibinfo {author} {\bibfnamefont {M.}~\bibnamefont
  {Itaya}}, \bibinfo {author} {\bibfnamefont {Y.}~\bibnamefont {Eto}}, \bibinfo
  {author} {\bibfnamefont {A.}~\bibnamefont {Kawamoto}},\ and\ \bibinfo
  {author} {\bibfnamefont {H.}~\bibnamefont {Taniguchi}},\ }\bibfield  {title}
  {\bibinfo {title} {Antiferromagnetic fluctuations in the organic
  superconductor {$\kappa$}-({BEDT-TTF})$_2${Cu(NCS)}$_2$ under pressure},\
  }\href {https://doi.org/10.1103/PhysRevLett.102.227003} {\bibfield  {journal}
  {\bibinfo  {journal} {Phys. Rev. Lett.}\ }\textbf {\bibinfo {volume} {102}},\
  \bibinfo {pages} {227003} (\bibinfo {year} {2009})}\BibitemShut {NoStop}%
\bibitem [{\citenamefont {Saito}\ and\ \citenamefont
  {Kawamoto}(2016)}]{Saito2016}%
  \BibitemOpen
  \bibfield  {author} {\bibinfo {author} {\bibfnamefont {Y.}~\bibnamefont
  {Saito}}\ and\ \bibinfo {author} {\bibfnamefont {A.}~\bibnamefont
  {Kawamoto}},\ }\bibfield  {title} {\bibinfo {title} {Determination of the
  hyperfine coupling tensor in organic conductors
  {$\kappa$}-({BEDT-TTF})$_2${X} ({X} = {Cu[N(CN)$_2$]Br}, {Cu(NCS)}$_2$) on
  central $^{13}${C} sites},\ }\href
  {https://doi.org/10.1016/j.ssnmr.2015.12.001} {\bibfield  {journal} {\bibinfo
   {journal} {Solid State Nucl. Magn. Reson.}\ }\textbf {\bibinfo {volume}
  {73}},\ \bibinfo {pages} {22} (\bibinfo {year} {2016})}\BibitemShut {NoStop}%
\bibitem [{\citenamefont {Taniguchi}\ \emph {et~al.}(2003)\citenamefont
  {Taniguchi}, \citenamefont {Miyashita}, \citenamefont {Uchiyama},
  \citenamefont {Satoh}, \citenamefont {M{\^o}ri}, \citenamefont {Okamoto},
  \citenamefont {Miyagawa}, \citenamefont {Kanoda}, \citenamefont {Hedo},\ and\
  \citenamefont {Uwatoko}}]{Taniguchi2003}%
  \BibitemOpen
  \bibfield  {author} {\bibinfo {author} {\bibfnamefont {H.}~\bibnamefont
  {Taniguchi}}, \bibinfo {author} {\bibfnamefont {M.}~\bibnamefont
  {Miyashita}}, \bibinfo {author} {\bibfnamefont {K.}~\bibnamefont {Uchiyama}},
  \bibinfo {author} {\bibfnamefont {K.}~\bibnamefont {Satoh}}, \bibinfo
  {author} {\bibfnamefont {N.}~\bibnamefont {M{\^o}ri}}, \bibinfo {author}
  {\bibfnamefont {H.}~\bibnamefont {Okamoto}}, \bibinfo {author} {\bibfnamefont
  {K.}~\bibnamefont {Miyagawa}}, \bibinfo {author} {\bibfnamefont
  {K.}~\bibnamefont {Kanoda}}, \bibinfo {author} {\bibfnamefont
  {M.}~\bibnamefont {Hedo}},\ and\ \bibinfo {author} {\bibfnamefont
  {Y.}~\bibnamefont {Uwatoko}},\ }\bibfield  {title} {\bibinfo {title}
  {Superconductivity at 14.2 {K} in layered organics under extreme pressure},\
  }\href {https://doi.org/10.1143/JPSJ.72.468} {\bibfield  {journal} {\bibinfo
  {journal} {J. Phys. Soc. Jpn.}\ }\textbf {\bibinfo {volume} {72}},\ \bibinfo
  {pages} {468} (\bibinfo {year} {2003})}\BibitemShut {NoStop}%
\bibitem [{\citenamefont {Kontani}(2003)}]{Kontani2003}%
  \BibitemOpen
  \bibfield  {author} {\bibinfo {author} {\bibfnamefont {H.}~\bibnamefont
  {Kontani}},\ }\bibfield  {title} {\bibinfo {title} {Origin of
  superconductivity in {$\beta'$}-({BEDT-TTF})$_2${ICl}$_2$ under high pressure
  and in {$\beta$}-({BEDT-TTF})$_2${X} at atmospheric pressure},\ }\href
  {https://doi.org/10.1103/PhysRevB.67.180503} {\bibfield  {journal} {\bibinfo
  {journal} {Phys. Rev. B}\ }\textbf {\bibinfo {volume} {67}},\ \bibinfo
  {pages} {180503(R)} (\bibinfo {year} {2003})}\BibitemShut {NoStop}%
\bibitem [{\citenamefont {Hirose}\ \emph {et~al.}(2012)\citenamefont {Hirose},
  \citenamefont {Misawa},\ and\ \citenamefont {Kawamoto}}]{Hirose2012}%
  \BibitemOpen
  \bibfield  {author} {\bibinfo {author} {\bibfnamefont {S.}~\bibnamefont
  {Hirose}}, \bibinfo {author} {\bibfnamefont {M.}~\bibnamefont {Misawa}},\
  and\ \bibinfo {author} {\bibfnamefont {A.}~\bibnamefont {Kawamoto}},\
  }\bibfield  {title} {\bibinfo {title} {Magnetic and electric properties of
  organic conductors probed by $^{13}${C}-{NMR} using selective-site
  substituted molecules},\ }\href {https://doi.org/10.3390/cryst2031034}
  {\bibfield  {journal} {\bibinfo  {journal} {Crystals}\ }\textbf {\bibinfo
  {volume} {2}},\ \bibinfo {pages} {1034} (\bibinfo {year} {2012})}\BibitemShut
  {NoStop}%
\bibitem [{\citenamefont {Tokumoto}\ \emph {et~al.}(1985)\citenamefont
  {Tokumoto}, \citenamefont {Bando}, \citenamefont {Anzai}, \citenamefont
  {Saito}, \citenamefont {Murata}, \citenamefont {Kajimura},\ and\
  \citenamefont {Ishiguro}}]{Tokumoto1985}%
  \BibitemOpen
  \bibfield  {author} {\bibinfo {author} {\bibfnamefont {M.}~\bibnamefont
  {Tokumoto}}, \bibinfo {author} {\bibfnamefont {H.}~\bibnamefont {Bando}},
  \bibinfo {author} {\bibfnamefont {H.}~\bibnamefont {Anzai}}, \bibinfo
  {author} {\bibfnamefont {G.}~\bibnamefont {Saito}}, \bibinfo {author}
  {\bibfnamefont {K.}~\bibnamefont {Murata}}, \bibinfo {author} {\bibfnamefont
  {K.}~\bibnamefont {Kajimura}},\ and\ \bibinfo {author} {\bibfnamefont
  {T.}~\bibnamefont {Ishiguro}},\ }\bibfield  {title} {\bibinfo {title}
  {Critical field anisotropy in an organic superconductor
  {$\beta$}-({BEDT-TTF})$_2${I}$_3$},\ }\href
  {https://doi.org/10.1143/JPSJ.54.869} {\bibfield  {journal} {\bibinfo
  {journal} {J. Phys. Soc. Jpn.}\ }\textbf {\bibinfo {volume} {54}},\ \bibinfo
  {pages} {869} (\bibinfo {year} {1985})}\BibitemShut {NoStop}%
\bibitem [{\citenamefont {Pake}(1948)}]{Pake1948}%
  \BibitemOpen
  \bibfield  {author} {\bibinfo {author} {\bibfnamefont {G.~E.}\ \bibnamefont
  {Pake}},\ }\bibfield  {title} {\bibinfo {title} {Nuclear resonance absorption
  in hydrated crystals: Fine structure of the proton line},\ }\href
  {https://doi.org/10.1063/1.1746878} {\bibfield  {journal} {\bibinfo
  {journal} {J. Chem. Phys.}\ }\textbf {\bibinfo {volume} {16}},\ \bibinfo
  {pages} {327} (\bibinfo {year} {1948})}\BibitemShut {NoStop}%
\bibitem [{\citenamefont {Kawai}\ and\ \citenamefont
  {Kawamoto}(2009)}]{Kawai2009}%
  \BibitemOpen
  \bibfield  {author} {\bibinfo {author} {\bibfnamefont {T.}~\bibnamefont
  {Kawai}}\ and\ \bibinfo {author} {\bibfnamefont {A.}~\bibnamefont
  {Kawamoto}},\ }\bibfield  {title} {\bibinfo {title} {$^{13}${C}-{NMR} study
  of charge ordering state in the organic conductor,
  {$\alpha$}-({BEDT-TTF})$_2${I}$_3$},\ }\href
  {https://doi.org/10.1143/JPSJ.78.074711} {\bibfield  {journal} {\bibinfo
  {journal} {J. Phys. Soc. Jpn.}\ }\textbf {\bibinfo {volume} {78}},\ \bibinfo
  {pages} {074711} (\bibinfo {year} {2009})}\BibitemShut {NoStop}%
\bibitem [{\citenamefont {Miyagawa}\ \emph {et~al.}(1997)\citenamefont
  {Miyagawa}, \citenamefont {Kawamoto},\ and\ \citenamefont
  {Kanoda}}]{Miyagawa1997}%
  \BibitemOpen
  \bibfield  {author} {\bibinfo {author} {\bibfnamefont {K.}~\bibnamefont
  {Miyagawa}}, \bibinfo {author} {\bibfnamefont {A.}~\bibnamefont {Kawamoto}},\
  and\ \bibinfo {author} {\bibfnamefont {K.}~\bibnamefont {Kanoda}},\
  }\bibfield  {title} {\bibinfo {title} {${}^{13}${C}-{NMR} study on
  {$\beta$}-({BEDT-TTF})$_2${I}$_3$},\ }\href
  {https://doi.org/10.1016/S0379-6779(97)80337-2} {\bibfield  {journal}
  {\bibinfo  {journal} {Synth. Met.}\ }\textbf {\bibinfo {volume} {85}},\
  \bibinfo {pages} {1537} (\bibinfo {year} {1997})}\BibitemShut {NoStop}%
\bibitem [{\citenamefont {Kuwata}\ \emph {et~al.}(2011)\citenamefont {Kuwata},
  \citenamefont {Itaya},\ and\ \citenamefont {Kawamoto}}]{Kuwata2011}%
  \BibitemOpen
  \bibfield  {author} {\bibinfo {author} {\bibfnamefont {Y.}~\bibnamefont
  {Kuwata}}, \bibinfo {author} {\bibfnamefont {M.}~\bibnamefont {Itaya}},\ and\
  \bibinfo {author} {\bibfnamefont {A.}~\bibnamefont {Kawamoto}},\ }\bibfield
  {title} {\bibinfo {title} {Low-frequency dynamics of
  {$\kappa$}-({BEDT-TTF})$_2${Cu(NCS)}$_2$ observed by $^{13}${C} {NMR}},\
  }\href {https://doi.org/10.1103/PhysRevB.83.144505} {\bibfield  {journal}
  {\bibinfo  {journal} {Phys. Rev. B}\ }\textbf {\bibinfo {volume} {83}},\
  \bibinfo {pages} {144505} (\bibinfo {year} {2011})}\BibitemShut {NoStop}%
\bibitem [{\citenamefont {Matsumoto}\ \emph {et~al.}(2014)\citenamefont
  {Matsumoto}, \citenamefont {Saito},\ and\ \citenamefont
  {Kawamoto}}]{Matsumoto2014}%
  \BibitemOpen
  \bibfield  {author} {\bibinfo {author} {\bibfnamefont {M.}~\bibnamefont
  {Matsumoto}}, \bibinfo {author} {\bibfnamefont {Y.}~\bibnamefont {Saito}},\
  and\ \bibinfo {author} {\bibfnamefont {A.}~\bibnamefont {Kawamoto}},\
  }\bibfield  {title} {\bibinfo {title} {Molecular motion and high-temperature
  paramagnetic phase in {$\kappa$}-({BEDT-TTF})$_2${Cu[N(CN)$_2$]Cl}},\ }\href
  {https://doi.org/10.1103/PhysRevB.90.115126} {\bibfield  {journal} {\bibinfo
  {journal} {Phys. Rev. B}\ }\textbf {\bibinfo {volume} {90}},\ \bibinfo
  {pages} {115126} (\bibinfo {year} {2014})}\BibitemShut {NoStop}%
\bibitem [{\citenamefont {Fortune}\ \emph {et~al.}(1992)\citenamefont
  {Fortune}, \citenamefont {Murata}, \citenamefont {Ikeda},\ and\ \citenamefont
  {Takahashi}}]{Fortune1992}%
  \BibitemOpen
  \bibfield  {author} {\bibinfo {author} {\bibfnamefont {N.~A.}\ \bibnamefont
  {Fortune}}, \bibinfo {author} {\bibfnamefont {K.}~\bibnamefont {Murata}},
  \bibinfo {author} {\bibfnamefont {K.}~\bibnamefont {Ikeda}},\ and\ \bibinfo
  {author} {\bibfnamefont {T.}~\bibnamefont {Takahashi}},\ }\bibfield  {title}
  {\bibinfo {title} {Competition between superconductivity and a new 20 {K}
  phase in $\beta$-({BEDT-TTF})$_2${I}$_3$: Specific heat measurements},\
  }\href {https://doi.org/10.1103/PhysRevLett.68.2933} {\bibfield  {journal}
  {\bibinfo  {journal} {Phys. Rev. Lett.}\ }\textbf {\bibinfo {volume} {68}},\
  \bibinfo {pages} {2933} (\bibinfo {year} {1992})}\BibitemShut {NoStop}%
\bibitem [{\citenamefont {Murata}\ \emph {et~al.}(1989)\citenamefont {Murata},
  \citenamefont {Ishibashi}, \citenamefont {Honda}, \citenamefont {Tokumoto},
  \citenamefont {Kinoshita},\ and\ \citenamefont {Anzai}}]{Murata1989}%
  \BibitemOpen
  \bibfield  {author} {\bibinfo {author} {\bibfnamefont {K.}~\bibnamefont
  {Murata}}, \bibinfo {author} {\bibfnamefont {M.}~\bibnamefont {Ishibashi}},
  \bibinfo {author} {\bibfnamefont {Y.}~\bibnamefont {Honda}}, \bibinfo
  {author} {\bibfnamefont {M.}~\bibnamefont {Tokumoto}}, \bibinfo {author}
  {\bibfnamefont {N.}~\bibnamefont {Kinoshita}},\ and\ \bibinfo {author}
  {\bibfnamefont {H.}~\bibnamefont {Anzai}},\ }\bibfield  {title} {\bibinfo
  {title} {{DC Hall} effect of the low-{$T_c$} state of
  $\beta$-({BEDT--TTF})$_2${I}$_3$},\ }\href
  {https://doi.org/10.1143/JPSJ.58.3469} {\bibfield  {journal} {\bibinfo
  {journal} {J. Phys. Soc. Jpn.}\ }\textbf {\bibinfo {volume} {58}},\ \bibinfo
  {pages} {3469} (\bibinfo {year} {1989})}\BibitemShut {NoStop}%
\bibitem [{\citenamefont {Kawamoto}\ \emph {et~al.}(1995)\citenamefont
  {Kawamoto}, \citenamefont {Miyagawa}, \citenamefont {Nakazawa},\ and\
  \citenamefont {Kanoda}}]{Kawamoto1995}%
  \BibitemOpen
  \bibfield  {author} {\bibinfo {author} {\bibfnamefont {A.}~\bibnamefont
  {Kawamoto}}, \bibinfo {author} {\bibfnamefont {K.}~\bibnamefont {Miyagawa}},
  \bibinfo {author} {\bibfnamefont {Y.}~\bibnamefont {Nakazawa}},\ and\
  \bibinfo {author} {\bibfnamefont {K.}~\bibnamefont {Kanoda}},\ }\bibfield
  {title} {\bibinfo {title} {Electron correlation in the $\kappa$-phase family
  of {BEDT-TTF} compounds studied by $^{13}${C} {NMR}, where {BEDT-TTF} is
  bis(ethylenedithio)tetrathiafulvalene},\ }\href
  {https://doi.org/10.1103/PhysRevB.52.15522} {\bibfield  {journal} {\bibinfo
  {journal} {Phys. Rev. B}\ }\textbf {\bibinfo {volume} {52}},\ \bibinfo
  {pages} {15522} (\bibinfo {year} {1995})}\BibitemShut {NoStop}%
\bibitem [{\citenamefont {Oshima}\ \emph {et~al.}(1988)\citenamefont {Oshima},
  \citenamefont {Mori}, \citenamefont {Inokuchi}, \citenamefont {Urayama},
  \citenamefont {Yamochi},\ and\ \citenamefont {Saito}}]{Oshima1988}%
  \BibitemOpen
  \bibfield  {author} {\bibinfo {author} {\bibfnamefont {K.}~\bibnamefont
  {Oshima}}, \bibinfo {author} {\bibfnamefont {T.}~\bibnamefont {Mori}},
  \bibinfo {author} {\bibfnamefont {H.}~\bibnamefont {Inokuchi}}, \bibinfo
  {author} {\bibfnamefont {H.}~\bibnamefont {Urayama}}, \bibinfo {author}
  {\bibfnamefont {H.}~\bibnamefont {Yamochi}},\ and\ \bibinfo {author}
  {\bibfnamefont {G.}~\bibnamefont {Saito}},\ }\bibfield  {title} {\bibinfo
  {title} {Shubnikov-de {Haas} effect and the {Fermi} surface in an
  ambient-pressure organic superconductor
  [bis(ethylenedithio)tetrathiafulvalene]$_2${Cu(NCS)}$_2$},\ }\href
  {https://doi.org/10.1103/PhysRevB.38.938} {\bibfield  {journal} {\bibinfo
  {journal} {Phys. Rev. B}\ }\textbf {\bibinfo {volume} {38}},\ \bibinfo
  {pages} {938} (\bibinfo {year} {1988})}\BibitemShut {NoStop}%
\end{thebibliography}
\end{document}